\documentclass[11pt]{article}
\usepackage[utf8]{inputenc}
\usepackage[T1]{fontenc}
\usepackage{lmodern,textcomp,microtype}
\usepackage[margin=1in]{geometry}
\usepackage{amsmath,amssymb,graphicx,calc,array,booktabs,longtable,multirow}
\usepackage[font=small,labelformat=empty]{caption}
\usepackage{authblk}
\usepackage[hidelinks]{hyperref}
\providecommand{\tightlist}{\setlength{\itemsep}{0pt}\setlength{\parskip}{0pt}}

\title{Street-scale Wet-Bulb Globe Temperature modelling for marathon heat-risk management}
\author[1,*]{Manmeet Singh}
\author[2]{Naveen Sudharsan}
\author[2]{Harsh Kamath}
\author[1]{Harmony Guercio}
\author[1]{Joshua Durkee}
\affil[1]{Department of Earth, Environmental, and Atmospheric Sciences, Western Kentucky University, Bowling Green, KY, USA}
\affil[2]{Jackson School of Geosciences, The University of Texas at Austin, Austin, TX, USA}
\affil[*]{Corresponding author: manmeet.singh@utexas.edu}
\date{Preprint submitted to \emph{Environmental Research: Health}}
\begin{document}
\maketitle
\begin{abstract}
Exertional heat illness is a leading medical risk at mass-participation marathons, and race medical teams act on wet-bulb globe temperature (WBGT) measured at a few points along the course. Street-scale radiation models could map heat stress between those points but have not been tested against these meters. We evaluated the graphics-processor implementation of the Solar and Longwave Environmental Irradiance Geometry model (SOLWEIG-GPU) against WBGT from five course stations of the Bank of America Chicago Marathon on five race days (2022--2026; 178 station-hours) and against the risk categories of the American College of Sports Medicine (ACSM). Forced by a global atmospheric reanalysis alone, the model read 3.9 \textdegree{}C too cold (root-mean-square error, RMSE, 4.5 \textdegree{}C). Forcing it with each station's temperature, humidity and wind reduced the bias to \ensuremath{-}1.52 \textdegree{}C (RMSE 1.9 \textdegree{}C) at the surveyed tripod positions, against \ensuremath{-}1.86 \textdegree{}C at the logged coordinates 4--26 m away. A natural wet-bulb formulation (+0.5 \textdegree{}C), aligned averaging periods (+0.4 \textdegree{}C) and sun--shade matching (+0.3 \textdegree{}C) reduced the bias to \ensuremath{-}0.3 \textdegree{}C (95\% interval \ensuremath{-}0.6 to 0.0 \textdegree{}C; RMSE 1.5 \textdegree{}C). All 15 high-risk station-hours (WBGT 23--28 \textdegree{}C) fell on one race morning, six of them within 0.5 \textdegree{}C of the threshold. The reanalysis-forced model flagged none, the sensor-forced model 2 and the corrected model 13 (95\% interval 60--98\%) with 1 false alarm, a ranking that held for thresholds of 22.5--24 \textdegree{}C; an open-field point model flagged all 15 with 10 false alarms. Street geometry alone did not reproduce differences between stations, which were driven by local meteorology. At midday, building and tree shade lowered WBGT by about 2.5 \textdegree{}C relative to open, sunlit ground. Street-scale WBGT modelling can support marathon heat-risk management if driven by local meteorology and carefully matched to sensor positions and averaging periods.

\medskip\noindent\textbf{Keywords:} heat stress, exertional heat illness, wet-bulb globe temperature, marathon, mean radiant temperature, urban microclimate
\end{abstract}

\section{Introduction}\label{introduction}

Heat is a leading environmental threat to the health of endurance runners. Exertional heat illness, including heat stroke, is a major medical concern in endurance sport, and it can occur even in cool conditions (Roberts 2006; Armstrong et al.~2007; Roberts et al.~2023). At mass-participation races, medical encounters and exertional heat stroke rise as the wet-bulb globe temperature (WBGT) increases (Roberts 2010; Breslow et al.~2021; Schroeder et al.~2023), and running performance declines (Ely et al.~2007; Vihma 2010). Race medical teams therefore monitor WBGT on race day. They tie alert levels, and decisions to slow, shorten or cancel a race, to risk categories such as those of the American College of Sports Medicine (ACSM): low below 18 \textdegree{}C, moderate at 18--23 \textdegree{}C, high at 23--28 \textdegree{}C and very high above 28 \textdegree{}C (Armstrong et al.~1996).

WBGT combines natural wet-bulb, black-globe and air temperatures (Yaglou and Minard 1957; ISO 2017). It responds to humidity, radiation and wind, but readings depend on instrument and siting details (Budd 2008). Portable monitors read differently from reference instruments, and some, such as the Kestrel heat-stress meters used here, calculate the natural wet bulb from onboard sensors rather than measuring it with a wetted wick (Cooper et al.~2017; Kestrel Instruments 2026), and WBGT varies with the surface and surroundings of a site (Pryor et al.~2017). Where no meter is present, WBGT is computed from meteorology. The physically based model of Liljegren et al.~(2008) is the usual choice (Lemke and Kjellstrom 2012), and simplified approximations are biased relative to explicit calculation (Grundstein and Cooper 2018; Kong and Huber 2022). Explicit point models have been applied cell by cell to reanalysis to produce gridded WBGT (Kong and Huber 2022), related approaches underpin global WBGT products (Brimicombe et al.~2023), and WBGT forecasts are now issued from numerical weather prediction (Clark et al.~2024). They represent an open, sunlit site, however, and ignore the shade, sky view and reflected heat that shape a runner's exposure on a city street.

A marathon course is not one site. At the Bank of America Chicago Marathon, Suriano et al.~(2026) measured WBGT at five course stations in 2022--2024. They found statistically and practically significant differences between stations, up to 2.6 \textdegree{}C in mean absolute difference during the race and up to 9.3 \textdegree{}C at single time steps, and concluded that multiple stations are needed to capture course variability. A few fixed stations still leave most of a 42 km course unobserved. Thorsson et al.~(2021) reached a related view at a half marathon in Gothenburg, comparing WBGT with a radiation-based index as a screening tool for heat-related casualties.

Street-scale radiation models could fill those gaps. SOLWEIG computes 3D shortwave and longwave fluxes and the mean radiant temperature (Tmrt) from surface models of buildings and vegetation (Lindberg et al.~2008; Lindberg and Grimmond 2011; Lindberg et al.~2016). It has been evaluated against measured Tmrt (G{\'a}l and K{\'a}ntor 2020), and shade is the main control on spatial differences in daytime pedestrian radiant load, while longwave emission from surrounding surfaces makes up most of the Tmrt budget (Middel and Krayenhoff 2019). Spatial heat-stress modelling has informed marathon planning, notably for Tokyo 2020 (Honjo et al.~2018; Kosaka et al.~2018; Vanos et al.~2019). SOLWEIG-GPU runs SOLWEIG on graphics processors at metre resolution over city-scale domains, outputting Tmrt and the Universal Thermal Climate Index (UTCI; Br{\"o}de et al.~2012) (Kamath et al.~2026a; see also Zonato et al.~2026). Version 2 adds WBGT (Kamath et al.~2026b), through a scheme developed for the present application (section 2.4). How well its WBGT matches the meters that race medical teams use, and whether it assigns the right risk category, has not been tested.

This study evaluates SOLWEIG-GPU WBGT against the five Chicago Marathon course stations on five race days, 2022--2026. We first ask how accurately the model reproduces observed WBGT when it is driven by reanalysis and when it is driven by the course sensors' own meteorology. We then examine what causes the remaining error, separating model physics and forcing from the way model cells are matched to sensors in space and time. Because race medical decisions rest on risk categories rather than on mean errors, we test whether the model assigns the correct ACSM category and whether it adds skill over the point WBGT models that underpin current gridded products. Finally, we test whether street geometry alone reproduces the differences between stations reported by Suriano et al.~(2026), and map the radiant pattern of WBGT across the course on the 2026 race day, the hottest in the record.

\section{Materials and methods}\label{materials-and-methods}

\subsection{Study sites and observations}\label{study-sites-and-observations}

We evaluate the model at five WBGT sensors on the Chicago Marathon course over five race days: 9 Oct 2022, 8 Oct 2023, 13 Oct 2024, 12 Oct 2025 and 11 Oct 2026. The sensors are the finish-line station (FC, Grant Park) and four on-course sites (AS5, AS11, AS15 and AS18; table 1). They logged air temperature, relative humidity, wind speed and WBGT every 5 min, from about 05:30 local time until the last runners had passed (up to about 16:00 at the finish). The network and its 2022--2024 records are described by Suriano et al.~(2026); the 2025 record comes from the same network. The 2026 record was collected by the Western Kentucky University (WKU) field team; its wind data were lost. Site photographs from 2026 show Kestrel 5400 heat-stress meters on tripods about 1.5 m above open pavement, placed in sun where possible. These meters use a 1-inch (25 mm) black globe and calculate natural wet bulb and WBGT from onboard air-temperature, humidity, pressure, globe and wind sensors (Kestrel Instruments 2026). The field team also surveyed the tripod coordinates, which lie 4--26 m from the coordinates recorded with the 2022--2025 observations (table 1). We assume the same positions for 2022--2025, because the sites are fixed course locations.

Hourly observed WBGT is the mean of the 5-min samples whose timestamps fall in that clock hour. Hours with fewer than three samples are dropped, leaving 178 station-hours. The number of hours differs between stations (table 1) because each station stopped recording once the last runners had passed it: aid stations are numbered along the course, so AS5, near the start, has the shortest record and the finish (FC) the longest. Observed hourly WBGT ranged from 5.4 to 25.5 \textdegree{}C.

\textbf{Table 1} Course WBGT sensors at their surveyed tripod positions, their setting in the 1 m rasters, and evaluated station-hours

{\def\LTcaptype{none} 
\begin{longtable}[]{@{}
  >{\raggedright\arraybackslash}p{(\linewidth - 8\tabcolsep) * \real{0.2000}}
  >{\raggedright\arraybackslash}p{(\linewidth - 8\tabcolsep) * \real{0.2000}}
  >{\raggedright\arraybackslash}p{(\linewidth - 8\tabcolsep) * \real{0.2000}}
  >{\raggedright\arraybackslash}p{(\linewidth - 8\tabcolsep) * \real{0.2000}}
  >{\raggedright\arraybackslash}p{(\linewidth - 8\tabcolsep) * \real{0.2000}}@{}}
\toprule\noalign{}
\begin{minipage}[b]{\linewidth}\raggedright
Sensor
\end{minipage} & \begin{minipage}[b]{\linewidth}\raggedright
Latitude (\textdegree{}N)
\end{minipage} & \begin{minipage}[b]{\linewidth}\raggedright
Longitude (\textdegree{}W)
\end{minipage} & \begin{minipage}[b]{\linewidth}\raggedright
Setting in the 1 m rasters
\end{minipage} & \begin{minipage}[b]{\linewidth}\raggedright
Hours evaluated, 2022--26
\end{minipage} \\
\midrule\noalign{}
\endhead
\bottomrule\noalign{}
\endlastfoot
FC & 41.8744 & 87.6192 & Open ground beside Grant Park tree rows; towers up to 263 m within 1 km & 46 \\
AS5 & 41.9467 & 87.6424 & Open ground; buildings up to 165 m within 1 km & 22 \\
AS11 & 41.8791 & 87.6569 & Open ground; buildings up to 131 m within 1 km & 32 \\
AS15 & 41.8627 & 87.6614 & Open ground; buildings up to 68 m within 1 km & 36 \\
AS18 & 41.8311 & 87.6234 & Open street; the logged point, 26 m away, lies under 17 m of tree canopy in the raster & 42 \\
\end{longtable}
}

\subsection{Static inputs and model domain}\label{static-inputs-and-model-domain}

Each sensor has its own 2 km \ensuremath{\times} 2 km domain at 1 m resolution, centred on its logged coordinates; the surveyed position lies within 30 m of the centre. The domain is large enough to include the downtown towers that shade FC, AS11 and AS15. The domains are cut from city-wide Chicago rasters (19,385 \ensuremath{\times} 28,235 cells, UTM zone 16N): a building-plus-terrain surface model, a bare-earth elevation model and a tree-canopy height model, derived from the airborne lidar survey of Cook County, Illinois, flown in 2017 for the US Geological Survey 3D Elevation Program (IL 4-County Cook 2017; public domain; U.S. Geological Survey 2019). Land cover is not used.

We run SOLWEIG-GPU 2.0.1 (Kamath et al.~2026b), which corrects vegetation shadow patches and the wall surface-temperature slope of earlier releases. Each domain is a single 2000 \ensuremath{\times} 2000 tile. Wall heights and aspects are computed once per domain on the CPU, and sky-view factors once on the GPU (patch option 2), then reused for every configuration and day. Each run saves hourly Tmrt, UTCI, WBGT and shadow rasters. The wind-coefficient and urban-heat-island options are off. Runs used NVIDIA RTX PRO 6000 Blackwell GPUs and took about 1--2 min per domain-day.

\subsection{Meteorological forcing}\label{meteorological-forcing}

The two main forcing configurations differ only in where the near-surface meteorology comes from (table 2); each is a 24 h file per sensor and race day in the own-met format of the Urban Multi-scale Environmental Predictor (UMEP; Lindberg et al.~2018).

ERA5-F is the reanalysis configuration. Every variable and hour comes from ERA5 (Hersbach et al.~2020), taken from the Open-Meteo historical archive (Zippenfenig 2024) for Grant Park, which returns the grid cell centred at 42.00 \textdegree{}N, 87.75 \textdegree{}W (elevation 185 m), about 18 km north-west of the finish; the cell lies over land, with its eastern edge at the lakeshore: 2 m air temperature and relative humidity, 10 m wind speed, surface pressure and downward shortwave radiation (Kdn). It represents what a street-scale model can achieve where no local observations exist.

SEN-F is the sensor-based configuration. During race hours, air temperature and relative humidity are the hourly means of that sensor's readings, and wind is the sensor's wind where it was logged; all other hours, and Kdn and pressure throughout, come from ERA5 as in ERA5-F. FC has no sensor wind in 2025, so those hours carry ERA5 10 m wind. For 2026, whose sensor wind was lost, race hours use the Weather Underground personal weather station West Loop -- Old St.~Pat's (station ID KILCHICA130; 41.879 \textdegree{}N, 87.643 \textdegree{}W; elevation 167 m), just east of AS11, averaged hourly from 15 min data. It recorded near-calm air (0--0.8 m s\textsuperscript{\ensuremath{-}1}), consistent with calm hours at O'Hare and Midway airports, whereas ERA5 gave 2--2.5 m s\textsuperscript{\ensuremath{-}1}. In both configurations, wind is floored at 0.5 m s\textsuperscript{\ensuremath{-}1}, the lower limit of the UTCI regression (Br{\"o}de et al.~2012).

Two variants of SEN-F test individual inputs. SEN-F/NSRDB replaces the ERA5 Kdn with global horizontal irradiance from the National Solar Radiation Database (NSRDB; Sengupta et al.~2018a), using its PSM v4 GOES product at 2 km and 5 min resolution (Sengupta et al.~2018b) at each sensor's own cell, averaged to the same hourly convention as ERA5. It covers 2022--2025, because NSRDB data for 2026 were not yet available. FC-COM applies the SEN-F file of the FC station to all five domains, so that only buildings and trees differ between sites.

\textbf{Table 2} Model configurations, post-processing corrections and point-model baselines

{\def\LTcaptype{none} 
\begin{longtable}[]{@{}
  >{\raggedright\arraybackslash}p{(\linewidth - 4\tabcolsep) * \real{0.3333}}
  >{\raggedright\arraybackslash}p{(\linewidth - 4\tabcolsep) * \real{0.3333}}
  >{\raggedright\arraybackslash}p{(\linewidth - 4\tabcolsep) * \real{0.3333}}@{}}
\toprule\noalign{}
\begin{minipage}[b]{\linewidth}\raggedright
Name
\end{minipage} & \begin{minipage}[b]{\linewidth}\raggedright
Description
\end{minipage} & \begin{minipage}[b]{\linewidth}\raggedright
Station-days
\end{minipage} \\
\midrule\noalign{}
\endhead
\bottomrule\noalign{}
\endlastfoot
ERA5-F & SOLWEIG-GPU forced entirely by ERA5 reanalysis & 25 \\
SEN-F & SOLWEIG-GPU forced by each sensor's air temperature, humidity and wind in race hours; ERA5 otherwise and for radiation and pressure & 25 \\
SEN-F/NSRDB & SEN-F with Kdn from NSRDB satellite irradiance & 20 (2022--2025) \\
FC-COM & SEN-F of the FC station applied to all five sites & 25 \\
SEN-F, corrected & SEN-F output with the four corrections TNWB, W2, SSM and TA (section 2.5) & 25 \\
LIL-SEN & Liljegren point model, sensor weather, ERA5 radiation & 25 \\
LIL-ERA5 & Liljegren point model, ERA5 only & 25 \\
LIL-MDW & Liljegren point model, Midway Airport weather, ERA5 radiation (supplementary material) & 20 \\
\end{longtable}
}

\subsection{WBGT in SOLWEIG-GPU}\label{wbgt-in-solweig-gpu}

SOLWEIG-GPU computes WBGT at every cell and hour from the modelled Tmrt and the forcing (Kamath et al.~2026b); the scheme was developed for this application. The wet-bulb temperature Tw is the isobaric (thermodynamic) wet-bulb temperature computed from air temperature, relative humidity and pressure with the method of Romps (2026), using the moist thermodynamics of Warren (2025); it is uniform across the domain at each hour. The black-globe temperature Tg of a standard 150 mm globe (emissivity \ensuremath{\varepsilon} = 0.95) follows from the globe heat balance, solved analytically for Tg following Shonk et al.~(2026):

\[\varepsilon\sigma\,T_g^4 + h_{cg}\,T_g = \varepsilon\sigma\,T_{mrt}^4 + h_{cg}\,T_a, \qquad h_{cg} = 6.3\,u^{0.6}D^{-0.4}\]

with temperatures in kelvin, \ensuremath{\sigma} the Stefan--Boltzmann constant, globe diameter D = 0.15 m and wind speed u floored at 0.15 m s\textsuperscript{\ensuremath{-}1}. WBGT then uses outdoor weights for sunlit cells and indoor weights for shaded cells:

\[\mathrm{WBGT} = 0.7\,T_w + 0.2\,T_g + 0.1\,T_a \quad (\text{sunlit}), \qquad \mathrm{WBGT} = 0.7\,T_w + 0.3\,T_g \quad (\text{shaded})\]

The scheme therefore resolves the radiant term (Tg) at street scale, while the wet-bulb term, which carries 70\% of the weight, is psychrometric and spatially uniform.

\subsection{Evaluation and corrections}\label{evaluation-and-corrections}

Model WBGT is the mean of the 3 \ensuremath{\times} 3 cells around each surveyed tripod position, read at each model hour; results at the logged coordinates are reported as a sensitivity test. We report mean bias (model minus observed), RMSE and Pearson r. To explain the remaining SEN-F error, we rebuild WBGT at each sensor from the saved Tmrt and forcing; the rebuild matches the model to within 0.13 \textdegree{}C. We then apply four corrections, each on top of those before it:

\begin{enumerate}
\def\labelenumi{\arabic{enumi}.}
\tightlist
\item
  Natural wet bulb (TNWB). The meters report a natural wet bulb calculated from their sensors, not the psychrometric wet bulb of the model, so TNWB aligns the model's wet-bulb definition with the meters' convention rather than correcting a physical wick measurement. Tw is replaced by the wick energy balance of Liljegren et al.~(2008): a wetted 7 mm \ensuremath{\times} 25.4 mm cylinder with emissivity 0.95, whose radiative environment is set by the cell's Tmrt.
\item
  Wind height (W2). Hours whose wind came from ERA5 are scaled from 10 m to the 1.5 m height of the tripods with a logarithmic profile (roughness length 0.5 m; factor 0.37).
\item
  Sun--shade matching (SSM). The model is read at the median Tmrt of sunlit cells within 25 m of the tripod, treating the sensor as sunlit. This bounds the remaining effect of sub-cell position error and shadow edges.
\item
  Time alignment (TA). The hourly observed mean spans h:00--h:55, so it is compared with the mean of model hours h and h+1.
\end{enumerate}

TNWB and W2 change the physics and the forcing; SSM and TA change only how model and observations are matched. The result is labelled SEN-F, corrected.

\subsection{Point WBGT baselines and uncertainty}\label{point-wbgt-baselines-and-uncertainty}

Two point-model baselines place the street-scale results in context. Both use the model of Liljegren et al.~(2008), the standard way of computing WBGT from meteorological data, which solves the energy balances of a 50.8 mm black globe and a natural wet-bulb wick for an open, flat and fully exposed site from solar radiation, its direct fraction and the solar zenith angle, with surface temperature set to air temperature. LIL-SEN is driven by the same sensor meteorology as SEN-F: each sensor's own air temperature, humidity and wind (2026: the Weather Underground wind), with ERA5 global and direct radiation. Because it differs from SEN-F only in ignoring buildings and trees, it isolates what the street-scale geometry adds. LIL-ERA5 is driven by ERA5 alone (2 m temperature and humidity, surface pressure and radiation at the same grid cell as ERA5-F, with 10 m wind scaled to the 1.5 m tripod height). It mirrors how gridded WBGT products and forecasts are produced (Kong and Huber 2022; Clark et al.~2024), and so represents the information available to race organisers without course sensors; compared with ERA5-F, it shows whether a street-scale model helps when only reanalysis is available. Baselines are evaluated at h:30, with ERA5 radiation averaged over h to h+1, to match the hourly observed mean. LIL-MDW, driven by Midway Airport METAR data, is reported in the supplementary material only, because the airport record lacks the 2025 race morning; the airport records are in UTC and were converted to local time.

Uncertainty is estimated with a block bootstrap. Whole station-days are resampled (2000 resamples, 25 blocks), because hours within a day are autocorrelated, and we report the 2.5th--97.5th percentiles of bias, RMSE and r.

\subsection{Risk categories and spatial tests}\label{risk-categories-and-spatial-tests}

Each station-hour is assigned an ACSM distance-running risk category from observed and from modelled WBGT: low (\textless18 \textdegree{}C), moderate (18--23 \textdegree{}C), high (23--28 \textdegree{}C) or very high (\textgreater28 \textdegree{}C) (Armstrong et al.~1996). We report the share of hours placed in the correct category, the share under- and over-classified, and how many observed high-risk hours each configuration identifies. Because all high-risk hours fall on one morning, we give Clopper--Pearson 95\% intervals for the detection rate, resample the 2026 stations (5000 block-bootstrap resamples), and repeat the detection count with the high-risk threshold set at 22.5, 23.0, 23.5 and 24.0 \textdegree{}C.

To test whether the model reproduces differences between stations, we take, for each hour with at least three stations reporting, every station's departure from that hour's cross-station mean, observed and modelled, for SEN-F and for FC-COM. Finally, we run the whole Chicago raster domain at 2 m for 11 Oct 2026 with the FC SEN-F file: 9,692 \ensuremath{\times} 14,117 cells in 40 tiles of 2000 \ensuremath{\times} 2000 cells with a 200 m overlap, which took about 1.2 h on one GPU. Lake Michigan, the Chicago River and areas without lidar have zero or lake-level elevation in the source rasters and are masked (elevation below 177.5 m); land cells are unaffected, because lower terrain does not obstruct their sky.

\section{Results}\label{results}

\subsection{Model skill under reanalysis and sensor-based forcing}\label{model-skill-under-reanalysis-and-sensor-based-forcing}

The forcing dominates the error (table 3). ERA5-F reads 3.9 \textdegree{}C too cold on average (95\% interval \ensuremath{-}4.6 to \ensuremath{-}3.3 \textdegree{}C; RMSE 4.5 \textdegree{}C), and SEN-F reduces the bias to \ensuremath{-}1.5 \textdegree{}C (\ensuremath{-}1.8 to \ensuremath{-}1.3 \textdegree{}C; RMSE 1.9 \textdegree{}C). Every one of the 25 station-days improves (figure 1).

\textbf{Table 3} WBGT skill of SOLWEIG-GPU under the two forcing configurations (178 station-hours, surveyed tripod positions)

{\def\LTcaptype{none} 
\begin{longtable}[]{@{}llll@{}}
\toprule\noalign{}
Configuration & Bias (\textdegree{}C) {[}95\% interval{]} & RMSE (\textdegree{}C) & r \\
\midrule\noalign{}
\endhead
\bottomrule\noalign{}
\endlastfoot
ERA5-F & \ensuremath{-}3.9 {[}\ensuremath{-}4.6, \ensuremath{-}3.3{]} & 4.5 & 0.91 \\
SEN-F & \ensuremath{-}1.5 {[}\ensuremath{-}1.8, \ensuremath{-}1.3{]} & 1.9 & 0.98 \\
\end{longtable}
}

The ERA5-F bias, averaged over all station-hours of each race, is largest on the clear, warm races (\ensuremath{-}5.0, \ensuremath{-}4.9 and \ensuremath{-}5.4 \textdegree{}C in 2022, 2025 and 2026) and smallest on the cool 2023 race (\ensuremath{-}1.6 \textdegree{}C). SEN-F still reads cold, and its bias follows the weather in the same way: it is smallest in 2023 (\ensuremath{-}0.8 \textdegree{}C; air temperature 8--12 \textdegree{}C, variable cloud) and largest in 2025 and 2026 (\ensuremath{-}2.3 and \ensuremath{-}1.9 \textdegree{}C). Read at the logged coordinates instead of the surveyed positions, SEN-F gives \ensuremath{-}1.86 \textdegree{}C (against \ensuremath{-}1.52 \textdegree{}C) and an RMSE of 2.3 \textdegree{}C. The largest difference is at AS18, where the logged point falls under tree canopy in the raster while the tripod stands in open street (station bias \ensuremath{-}2.6 \textdegree{}C at the logged point and \ensuremath{-}1.7 \textdegree{}C at the tripod).

\begin{figure}[htbp]\centering
\includegraphics[width=\linewidth]{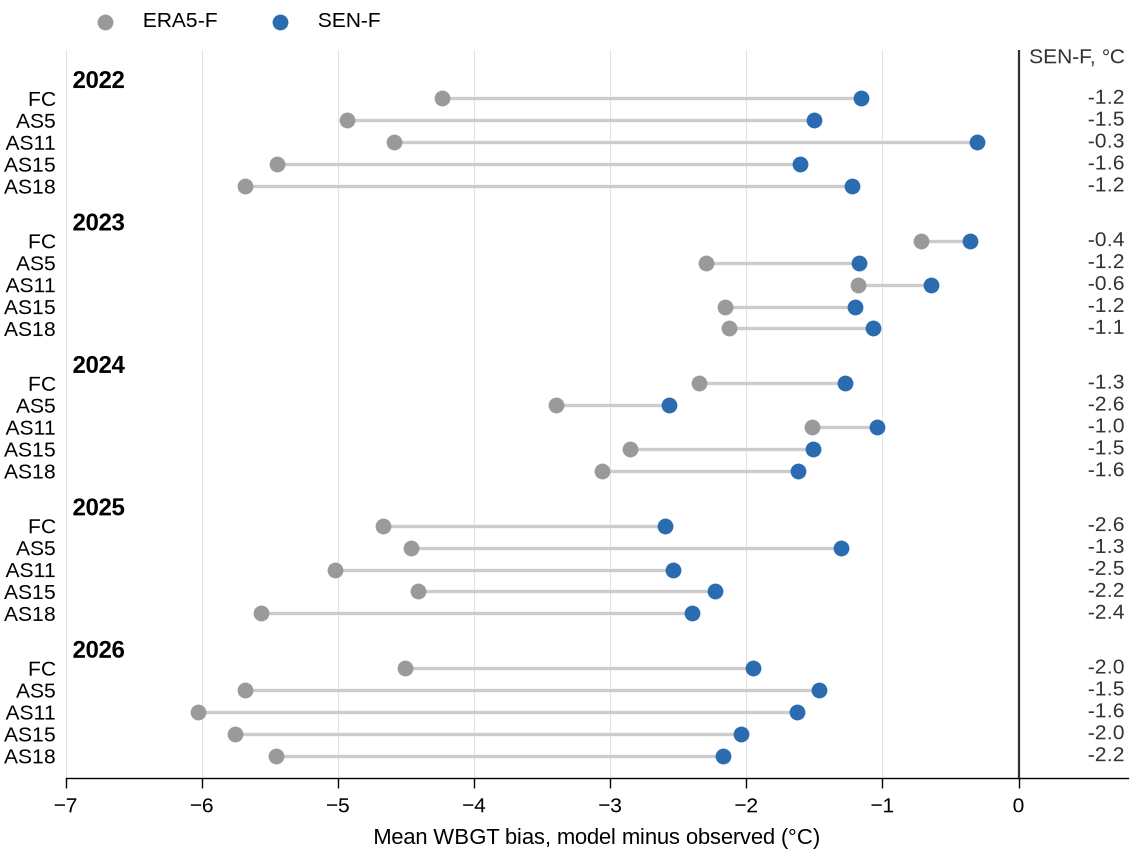}
\caption*{\textbf{Figure 1.} Mean WBGT bias (model minus observed) by station and race day for SOLWEIG-GPU under ERA5-F (grey) and SEN-F (blue) forcing, read at the surveyed tripod positions. Hourly means with at least three 5 min samples.}
\end{figure}

\subsection{Attribution of the remaining cold bias}\label{attribution-of-the-remaining-cold-bias}

The four corrections take the SEN-F bias from \ensuremath{-}1.5 to \ensuremath{-}0.3 \textdegree{}C (figure 2), with physics and matching contributing about equally.

The choice of radiation source matters little at the sensors. SEN-F/NSRDB and SEN-F have the same bias over 2022--2025 (\ensuremath{-}1.45 and \ensuremath{-}1.44 \textdegree{}C over 145 station-hours; RMSE 1.88 and 1.90 \textdegree{}C). The mean hourly change is at most 0.27 \textdegree{}C on any race day, including the partly cloudy 2024 race, when the two sources differ by up to 190 W m\textsuperscript{\ensuremath{-}2} in an hour. Radiation enters WBGT only through the globe term, with a weight of 0.2.

The SEN-F bias does, however, scale with sunshine. It is about \ensuremath{-}0.9 \textdegree{}C when Kdn is below 50 W m\textsuperscript{\ensuremath{-}2} and about \ensuremath{-}1.8 \textdegree{}C above that, which points to the radiation-sensitive parts of the comparison: the wet bulb, the shade at the sensor cell and the wind that cools both.

The natural wet bulb (TNWB) is the largest single term (+0.53 \textdegree{}C). At the sunlit tripod cells the Liljegren wick sits 0.8 \textdegree{}C above the psychrometric wet bulb on average (range \ensuremath{-}0.5 to 3.4 \textdegree{}C), and the gap grows in sun and calm air. Scaling the remaining ERA5 wind to sensor height (W2) adds only 0.06 \textdegree{}C when pooled, because only FC in 2025 still carries ERA5 wind in race hours; its importance shows in 2026, when a test run with ERA5 wind in place of the near-calm street-level record gave a SEN-F bias of \ensuremath{-}2.5 instead of \ensuremath{-}1.9 \textdegree{}C. Sun--shade matching (SSM) adds 0.27 \textdegree{}C. At the surveyed positions most sensor cells are sunlit at midday (about 75\% of 12--15 h at FC, AS11 and AS18), but AS15 lies in modelled shade for most of the afternoon although its meter was in sun; at the logged coordinates this term was 0.92 \textdegree{}C, so most of it reflected position error. Time alignment (TA) adds 0.37 \textdegree{}C, because an hourly observed mean is centred near h:30, so that on a warming morning a model snapshot at h:00 reads about 0.5 \textdegree{}C low.

For SEN-F, corrected, the bias by year is +0.7, \ensuremath{-}0.1, \ensuremath{-}1.3, \ensuremath{-}0.8 and \ensuremath{-}0.1 \textdegree{}C (2022--2026), the bias by station 0.0 to \ensuremath{-}0.4 \textdegree{}C, and the RMSE 1.5 \textdegree{}C. 2022 overshoots because its sensors logged nearly calm air (0.6 m s\textsuperscript{\ensuremath{-}1} mean).

\begin{figure}[htbp]\centering
\includegraphics[width=\linewidth]{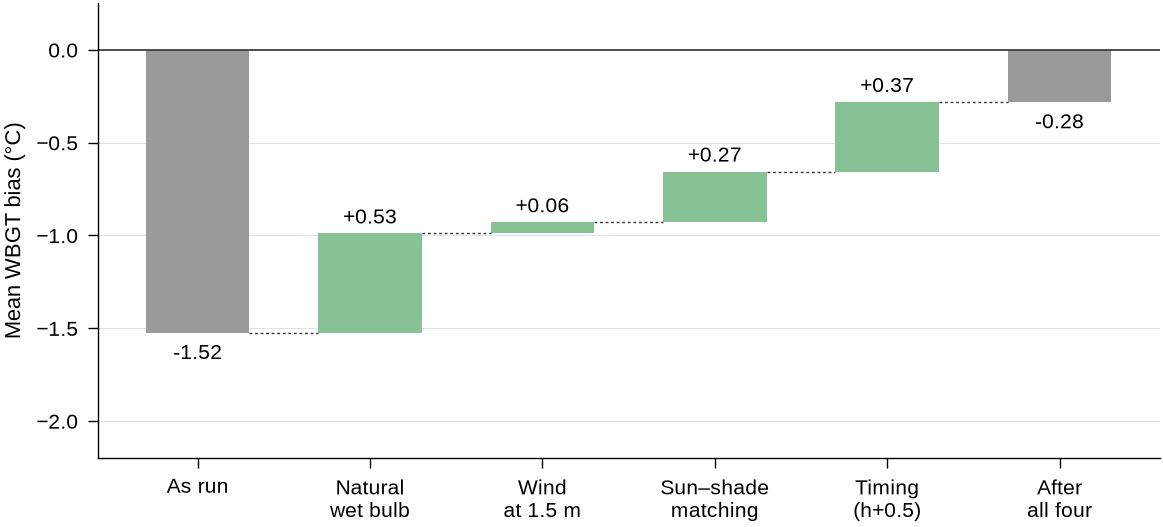}
\caption*{\textbf{Figure 2.} Cumulative attribution of the mean SEN-F bias over 178 station-hours (2022--2026). Each correction is applied on top of those before it: TNWB (Liljegren natural wet bulb), W2 (reanalysis wind scaled to the 1.5 m tripod height), SSM (sun--shade matching: median of sunlit cells within 25 m of the tripod) and TA (time alignment: model averaged over h and h+1).}
\end{figure}

\subsection{Comparison with point WBGT models}\label{comparison-with-point-wbgt-models}

SEN-F, corrected, is the only configuration whose 95\% interval includes zero bias, and it has the lowest RMSE (figure 3). LIL-SEN is the best point model but reads warm (+1.1 \textdegree{}C, 95\% interval +0.7 to +1.5 \textdegree{}C; RMSE 1.9 \textdegree{}C). LIL-ERA5 reads cold (\ensuremath{-}0.8 \textdegree{}C; RMSE 2.3 \textdegree{}C) and, like ERA5-F, tracks hourly changes least well (r = 0.91, against 0.95--0.98 for the others).

The signs of the biases bracket the observations. The open-field point model assumes full sun, an unobstructed sky and ground at air temperature, so it overstates the radiant load on a city street. SEN-F read at the tripod cell still understates it, through the psychrometric wet bulb, the averaging offset and residual shade. Once these are corrected, the street model lands on the observations. Its RMSE gain over LIL-SEN is modest (1.5 against 1.9 \textdegree{}C, with overlapping intervals).

Without local meteorology the order reverses. LIL-ERA5 (\ensuremath{-}0.8 \textdegree{}C) is much closer to the observations than ERA5-F (\ensuremath{-}3.9 \textdegree{}C), although both are driven by the same reanalysis. ERA5-F applies 10 m wind at sensor height, uses the psychrometric wet bulb, places several sensor cells in modelled shade and compares a snapshot at h:00 with an hourly mean, and each of these makes it colder; LIL-ERA5 scales the wind to the tripod height, uses a natural wet bulb, assumes full sun and is evaluated at h:30. The street-scale geometry is therefore no substitute for local forcing: driven by reanalysis alone, SOLWEIG-GPU is less accurate at the sensors than the simple point model.

\begin{figure}[htbp]\centering
\includegraphics[width=\linewidth]{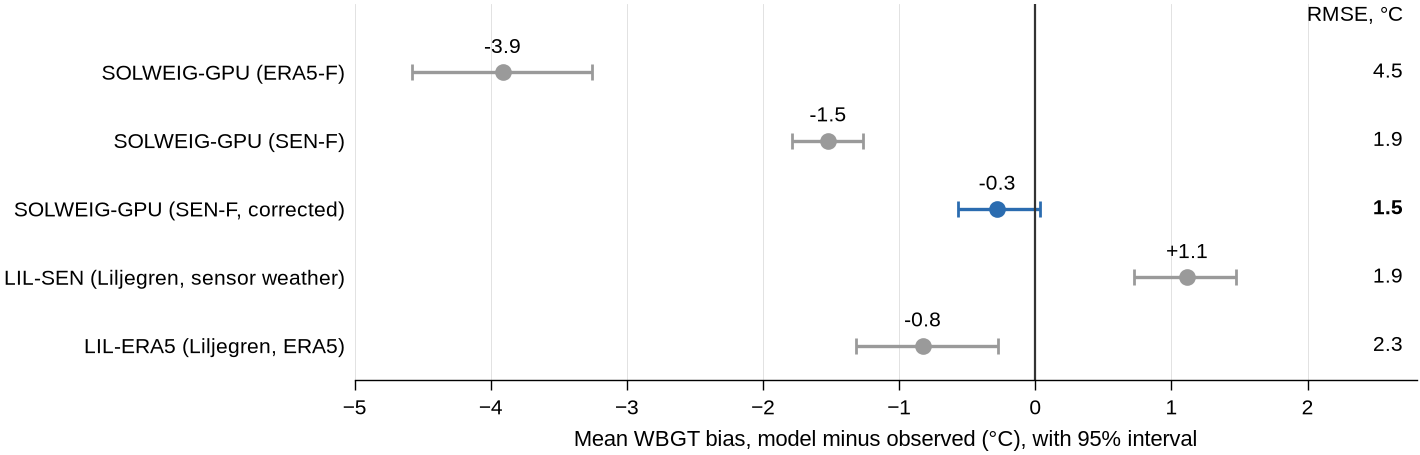}
\caption*{\textbf{Figure 3.} Mean WBGT bias with 95\% block-bootstrap intervals (2000 resamples over 25 station-days) for SOLWEIG-GPU under ERA5-F, SEN-F and SEN-F, corrected, and for the Liljegren point models LIL-SEN and LIL-ERA5; RMSE on the right.}
\end{figure}

\subsection{Risk categories}\label{risk-categories}

Observed WBGT placed 114 station-hours in the ACSM low category, 49 in moderate and 15 in high; none reached very high. All 15 high-risk hours occurred on race day 2026, from 10:00 onward at AS11, AS15 and AS18 and from 12:00 at FC; AS5 stopped reporting at 10:00 (figure 4).

\textbf{Table 4} Agreement with the observed ACSM risk category over 178 station-hours, and detection of the 15 observed high-risk hours (WBGT 23--28 \textdegree{}C)

{\def\LTcaptype{none} 
\begin{longtable}[]{@{}
  >{\raggedright\arraybackslash}p{(\linewidth - 10\tabcolsep) * \real{0.1667}}
  >{\raggedright\arraybackslash}p{(\linewidth - 10\tabcolsep) * \real{0.1667}}
  >{\raggedright\arraybackslash}p{(\linewidth - 10\tabcolsep) * \real{0.1667}}
  >{\raggedright\arraybackslash}p{(\linewidth - 10\tabcolsep) * \real{0.1667}}
  >{\raggedright\arraybackslash}p{(\linewidth - 10\tabcolsep) * \real{0.1667}}
  >{\raggedright\arraybackslash}p{(\linewidth - 10\tabcolsep) * \real{0.1667}}@{}}
\toprule\noalign{}
\begin{minipage}[b]{\linewidth}\raggedright
Configuration
\end{minipage} & \begin{minipage}[b]{\linewidth}\raggedright
Correct category
\end{minipage} & \begin{minipage}[b]{\linewidth}\raggedright
Under-classified
\end{minipage} & \begin{minipage}[b]{\linewidth}\raggedright
Over-classified
\end{minipage} & \begin{minipage}[b]{\linewidth}\raggedright
High-risk hours identified
\end{minipage} & \begin{minipage}[b]{\linewidth}\raggedright
False high-risk hours
\end{minipage} \\
\midrule\noalign{}
\endhead
\bottomrule\noalign{}
\endlastfoot
ERA5-F & 64\% & 36\% & 0\% & 0 of 15 & 0 \\
SEN-F & 75\% & 25\% & 0\% & 2 of 15 & 0 \\
SEN-F, corrected & 87\% & 9\% & 4\% & 13 of 15 & 1 \\
LIL-SEN & 87\% & 2\% & 12\% & 15 of 15 & 10 \\
LIL-ERA5 & 84\% & 16\% & 1\% & 12 of 15 & 1 \\
\end{longtable}
}

The cold bias has a direct safety consequence (table 4). ERA5-F would have reported low or moderate risk for every high-risk hour of 2026, and SEN-F reported moderate risk for 13 of them. SEN-F, corrected, identifies 13 of the 15, with 1 false high-risk hour. LIL-SEN identifies all 15 but raises 10 false alarms, consistent with its warm bias, and LIL-ERA5 misses 3, with 1 false alarm.

These counts rest on a single morning, and six of the 15 observed high-risk hours lie within 0.5 \textdegree{}C of the 23 \textdegree{}C threshold. The detection rate of SEN-F, corrected, has a Clopper--Pearson 95\% interval of 60--98\% (73--100\% when the 2026 stations are resampled), and its two misses are near-misses (22.85 \textdegree{}C against an observed 23.38 \textdegree{}C at AS18, and 22.90 \textdegree{}C against 23.19 \textdegree{}C at FC). The ranking of the configurations holds when the threshold is moved between 22.5 and 24.0 \textdegree{}C (table S5): ERA5-F detects none of the high-risk hours at any threshold and SEN-F at most 2, SEN-F, corrected, detects 5--16 with 1--3 false alarms, and LIL-SEN detects all of them with 10--13 false alarms.

\begin{figure}[htbp]\centering
\includegraphics[width=\linewidth]{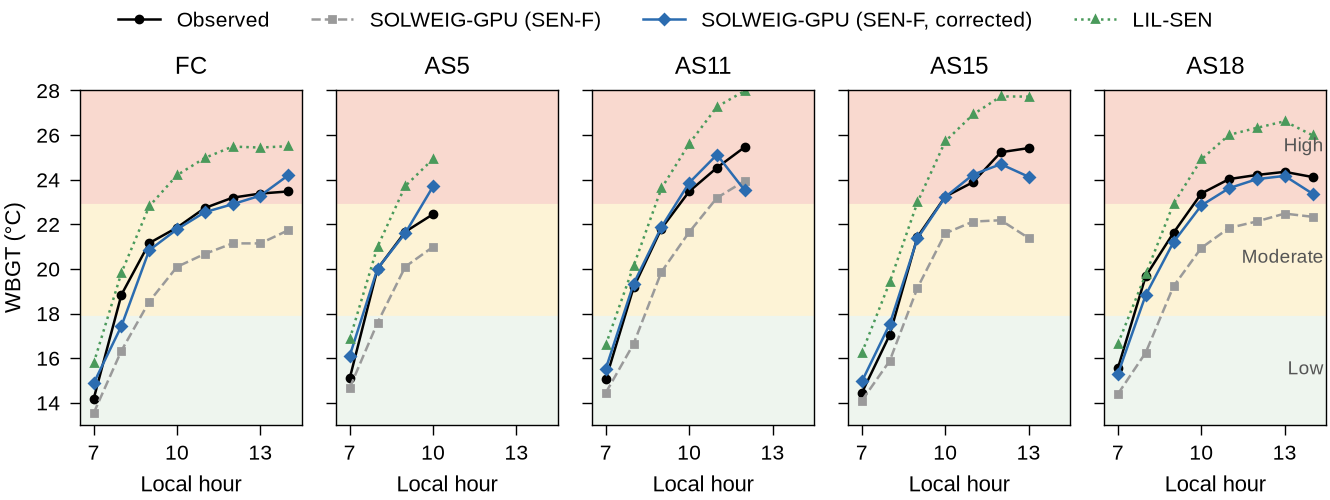}
\caption*{\textbf{Figure 4.} Hourly WBGT at the five course stations on race day, 11 Oct 2026, against the ACSM distance-running risk categories (shading: low < 18 \textdegree{}C, moderate 18--23 \textdegree{}C, high 23--28 \textdegree{}C): observations (black), SOLWEIG-GPU SEN-F (grey), SEN-F, corrected (blue) and LIL-SEN (green).}
\end{figure}

\subsection{Differences between stations}\label{differences-between-stations}

Reproducing the differences between stations is harder than reproducing their average. Over 36 hours with at least three stations reporting (161 station-hours), the observed spread between stations averages 2.0 \textdegree{}C (table 5).

\textbf{Table 5} Reproduction of station-to-station WBGT differences (departure from the hourly cross-station mean; 36 h, 161 station-hours)

{\def\LTcaptype{none} 
\begin{longtable}[]{@{}llll@{}}
\toprule\noalign{}
Configuration & r of departures & Correct sign & Mean spread (\textdegree{}C) \\
\midrule\noalign{}
\endhead
\bottomrule\noalign{}
\endlastfoot
SEN-F & 0.57 & 75\% & 1.7 \\
LIL-SEN & 0.51 & 75\% & 1.8 \\
FC-COM & \ensuremath{-}0.06 & 50\% & 0.5 \\
ERA5-F & \ensuremath{-}0.03 & 50\% & 0.3 \\
\end{longtable}
}

SEN-F reproduces the size of the spread and part of its pattern, slightly better than LIL-SEN. FC-COM, in which only buildings and trees differ between sites, has no skill: its departures are uncorrelated with the observations and its spread is a quarter of the observed value. ERA5-F behaves the same way, because its forcing is also common to all sites. The station differences reported by Suriano et al.~(2026) are therefore driven mainly by local air temperature, humidity and wind, such as lakefront against inland sites, not by street geometry at the sensor cell. AS18 is observed to be the warmest station in four of the five years, whereas FC-COM ranks AS11 warmest and AS15, in modelled afternoon shade, coolest in every year.

\subsection{Course-wide radiant pattern on race day 2026}\label{course-wide-radiant-pattern-on-race-day-2026}

Under the FC SEN-F forcing applied city-wide, the model separates sun from shade sharply but varies little otherwise (figure 5). At 12:00 CDT, WBGT over open ground spans 18.4--21.4 \textdegree{}C (5th--95th percentile; median 21.0 \textdegree{}C). The distribution is bimodal, with almost no cells between 19.4 and 20.8 \textdegree{}C. About 60\% of open ground is sunlit (median 21.2 \textdegree{}C) and about 40\% lies in building or tree shade (median 18.7 \textdegree{}C). In the Loop, the street canyons north and west of Grant Park are largely shaded at midday, while the lawns and plazas around the finish are fully exposed. This sun--shade contrast of about 2.5 \textdegree{}C exceeds the mean spread between the five stations (2.0 \textdegree{}C) and is invisible to the station network. The map is uncorrected SEN-F output under one forcing, so its absolute values inherit the cold bias of section 3.1 and it lacks the lake-breeze and urban-heat gradients behind the observed station differences; its value lies in the relative pattern.

\begin{figure}[htbp]\centering
\includegraphics[width=\linewidth]{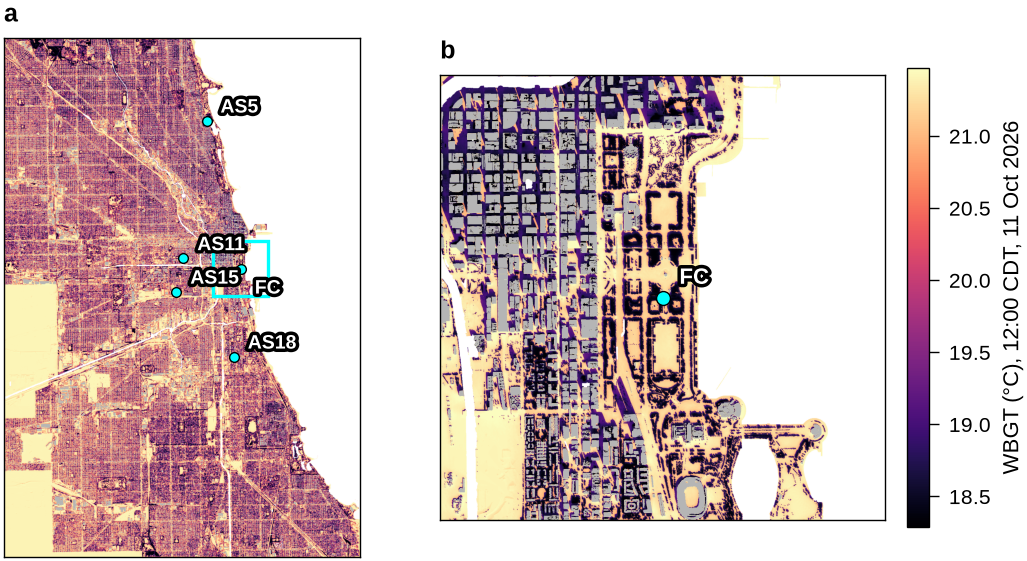}
\caption*{\textbf{Figure 5.} WBGT at 12:00 CDT on race day, 11 Oct 2026, from SOLWEIG-GPU at 2 m under the FC SEN-F forcing applied city-wide. (a) Whole raster domain with the five course stations at their surveyed positions; (b) 3 km \ensuremath{\times} 3 km around the finish (FC). Buildings grey; Lake Michigan, the river and areas without lidar white.}
\end{figure}

\section{Discussion}\label{discussion}

\subsection{Implications for race-day heat-risk management}\label{implications-for-race-day-heat-risk-management}

For runner safety, the key question is whether a model places conditions in the right risk category, not only how small its mean error is. Forced by reanalysis, SOLWEIG-GPU would have under-classified more than a third of station-hours and missed every high-risk hour on the hottest race day in the record. Forced by the sensors but uncorrected, it still missed 13 of the 15. The point of a heat-stress model on race day is to warn, so that error is the costly one. SEN-F, corrected, identified 13 of 15 high-risk hours with one false alarm, a balance between the missed warnings of the uncorrected configurations and the over-warning of LIL-SEN. LIL-SEN is conservative: it always flagged high risk when it occurred, but at the cost of 10 false alarms, which in practice could prompt unnecessary pace warnings or course changes.

These results support a division of labour. The course stations remain the reference for race-day decisions (Suriano et al.~2026). A calibrated street-scale model could add three things: forecasts of where and when high-risk conditions will first appear along the course, guidance on placing medical tents, cooling and water stations in exposed segments, and identification of shaded segments where runners and spectators could find relief. The 2.5 \textdegree{}C midday contrast between sun and shade in 2026 is about half the 5 \textdegree{}C width of an ACSM risk category, so shade can move conditions a substantial part of the way from one category toward the next. These safety results come from a single hot morning and should be confirmed over more race days.

\subsection{Forcing quality}\label{forcing-quality}

The forcing mattered more than any model change: moving from ERA5-F to SEN-F reduced the bias by 2.4 \textdegree{}C and improved every station-day. Reanalysis misrepresents the near-surface air of a city street on a race morning, and its 10 m wind applied at sensor height cools both the globe and the wick. In 2026 the race morning was nearly calm, and the street-level wind record removed most of that year's remaining bias. Course networks that log WBGT should log wind at the same height, and models should not be fed 10 m wind without correction. The ERA5 grid cell used here lies over land, so lake contamination of the reanalysis is unlikely to explain the ERA5-F cold bias, but its distance from the lakeshore course adds representativeness error, for example under a lake breeze. The radiation source, by contrast, mattered little at the sensors: SEN-F/NSRDB and SEN-F gave the same skill.

\subsection{Matching the model to the sensor}\label{matching-the-model-to-the-sensor}

How model cells are matched to meters matters as much as model physics. A 1 m model resolves tree and building shadows sharply, so a few metres of position error can move a sensor between sun and shade. Reading the model at the surveyed tripod positions instead of the logged coordinates, 4--26 m away, reduced the SEN-F bias from \ensuremath{-}1.86 to \ensuremath{-}1.52 \textdegree{}C; at AS18 the logged point fell under tree canopy while the tripod stood in open street. Once the true positions were used, the remaining SSM term shrank from 0.92 to 0.27 \textdegree{}C. TA adds a smaller, systematic offset, because an hourly mean of 5 min readings is centred near h:30, not h:00. Together, position, SSM and TA moved the bias by about 1.0 \textdegree{}C, against 0.6 \textdegree{}C for TNWB and W2. Evaluations of street-scale models against point meters should report both, and we suggest they become standard practice, alongside surveyed tripod coordinates and photographs. This echoes long-standing cautions that WBGT readings depend on instrument and site (Budd 2008; Cooper et al.~2017; Pryor et al.~2017).

\subsection{Natural wet bulb}\label{natural-wet-bulb}

SOLWEIG-GPU uses the isobaric wet-bulb temperature, which ignores the radiative heating and wind-dependent ventilation of a natural wet-bulb wick. The Kestrel meters do not measure a wick either: they calculate natural wet bulb from their onboard sensors, and a Kestrel unit read slightly high against a reference instrument (mean absolute error 0.95 \textdegree{}C; Cooper et al.~2017). TNWB, the largest single correction (+0.5 \textdegree{}C on average at the sunlit tripod cells), therefore mainly aligns the model's wet-bulb definition with the meters' convention; it does not show which of the two is closer to a true natural wet bulb, and part of the remaining cold bias may reflect meters that read high. The direction of the correction is consistent with the finding that devices using a psychrometric rather than a natural wet bulb tend to underestimate WBGT, especially at low wind speed (Cooper et al.~2017). A natural-wet-bulb option in the model code would make model and meters directly comparable; ours was an offline approximation that used the human-body Tmrt for a cylindrical wick.

\subsection{What a street-scale model adds}\label{what-a-street-scale-model-adds}

At the sensors, the gain over a point model is real but modest; SEN-F, corrected, is unbiased and has a lower RMSE than LIL-SEN, but the intervals overlap. With reanalysis forcing alone the street-scale model is less accurate than the point model, so its value depends on local meteorology. Between stations, the model can help only with spatially varying forcing. FC-COM shows that the station differences reported by Suriano et al.~(2026) come mostly from near-surface meteorology. Driven by one station, SOLWEIG-GPU maps where shade and sky view change the radiant load along the course, but not the lake-breeze or urban-heat gradients. Coupling it to kilometre-scale urban forcing, such as convection-allowing forecasts, urban-parameterised regional models or bias-corrected gridded analyses, is the natural next step, and would support the race-week planning uses described in section 4.1.

\subsection{Limitations}\label{limitations}

The study has several limitations. The sample is small: five sensors and 178 station-hours with one meter type, and all high-risk conditions fell on a single morning, with six of the 15 high-risk hours within 0.5 \textdegree{}C of the threshold. The meters themselves calculate natural wet bulb and use a 25 mm globe corrected internally to the standard globe, and a Kestrel unit has been found to read slightly high against a reference instrument (Cooper et al.~2017). Solar radiation was not measured on site but taken from reanalysis or satellite retrievals; swapping one for the other changed WBGT at the sensors by at most 0.27 \textdegree{}C, although the sensitivity may be larger at fully sunlit sites. The natural wet-bulb and sun--shade corrections were applied after the model run rather than within it, and the 2026 tripod positions were assumed for earlier years. A single Weather Underground station of unknown exposure supplied the 2026 wind for all five sites. Building and tree heights come from a single 2017 lidar survey, so buildings constructed since then are missing; trees are treated as fully leafed; and the course-wide map averages the 1 m surface model to 2 m. Finally, we evaluate exposure rather than health outcomes; linking modelled WBGT along the course to medical-tent records is a natural extension.

\section{Conclusions}\label{conclusions}

Driven by ERA5 reanalysis alone, SOLWEIG-GPU reads WBGT at the Chicago Marathon course stations 3.9 \textdegree{}C too cold, and is less accurate than a simple point model driven by the same reanalysis. Sensor-based forcing reduces the bias to \ensuremath{-}1.5 \textdegree{}C and improves all 25 station-days, and reanalysis wind applied at sensor height is a major error source in calm conditions, so WBGT networks should log wind at sensor height. How the model is matched to the meters matters as much as its physics: reading it at coordinates 4--26 m from the tripods adds 0.34 \textdegree{}C of cold bias, and with surveyed positions, a natural wet bulb, sun--shade matching and aligned averaging periods the bias is \ensuremath{-}0.3 \textdegree{}C (95\% interval \ensuremath{-}0.6 to 0.0 \textdegree{}C) with an RMSE of 1.5 \textdegree{}C.

These steps decide whether the model is useful for safety. On the 2026 race day, SOLWEIG-GPU identified none of 15 high-risk hours under ERA5-F, 2 under SEN-F and 13 under SEN-F, corrected (95\% interval 60--98\%), with 1 false alarm, whereas an open-field point model identified all 15 with 10 false alarms. Under one common forcing the model does not reproduce the differences between stations, which are driven by local meteorology. Course-wide heat-risk mapping therefore needs spatially varying forcing alongside street geometry, which on its own lowers midday WBGT by about 2.5 \textdegree{}C in shade.

\section*{Data availability statement}\label{data-availability-statement}
\addcontentsline{toc}{section}{Data availability statement}

The course-sensor WBGT observations are available from the authors upon reasonable request. Model outputs at the sensors, the forcing files, the evaluation tables and the analysis scripts will be deposited in Zenodo on acceptance, and the DOI will be given in the published article. ERA5 data are available from the Copernicus Climate Data Store, NSRDB data from the NREL Open Energy Data Initiative on Amazon Web Services, and the lidar point clouds behind the Chicago surface rasters from the US Geological Survey 3D Elevation Program (public domain).

\section*{Code availability}\label{code-availability}
\addcontentsline{toc}{section}{Code availability}

SOLWEIG-GPU 2.0.1 is open source under the GPL-3.0 licence and available from the Python Package Index and GitHub (Kamath et al.~2026b). The forcing, evaluation, baseline, attribution and figure scripts will be released with the Zenodo deposit.

\section*{Use of AI tools}\label{use-of-ai-tools}
\addcontentsline{toc}{section}{Use of AI tools}

Claude (Anthropic) was used to help write the data-processing and analysis scripts and to draft and edit the manuscript text. The authors directed the analysis, checked the code and its outputs, checked every reference against its Crossref, PubMed or publisher record, and take full responsibility for the content.

\section*{Author contributions}\label{author-contributions}
\addcontentsline{toc}{section}{Author contributions}

Manmeet Singh: methodology, software, formal analysis, visualization, writing (original draft). Naveen Sudharsan: methodology, software, formal analysis, visualization, writing (review and editing). Harsh Kamath: methodology, software, formal analysis, visualization, writing (review and editing). Harmony Guercio: investigation, data curation, writing (review and editing). Joshua Durkee: conceptualization, investigation, resources, writing (review and editing).

\section*{Ethics statement}\label{ethics-statement}
\addcontentsline{toc}{section}{Ethics statement}

This study used environmental measurements only and involved no human participants, so ethical approval was not required.

\section*{Acknowledgments}\label{acknowledgments}
\addcontentsline{toc}{section}{Acknowledgments}

We thank the Western Kentucky University field team for collecting the course-sensor data and the Bank of America Chicago Marathon for supporting the measurements.

\section*{Funding}\label{funding}
\addcontentsline{toc}{section}{Funding}

This research received no specific grant from any funding agency in the public, commercial or not-for-profit sectors.

\section*{Conflict of interest}\label{conflict-of-interest}
\addcontentsline{toc}{section}{Conflict of interest}

The authors declare no competing interests.

\section*{References}\label{references}
\addcontentsline{toc}{section}{References}

Armstrong LE, Casa DJ, Millard-Stafford M, Moran DS, Pyne SW, Roberts WO (2007) American College of Sports Medicine position stand: exertional heat illness during training and competition. Med Sci Sports Exerc 39:556--572. https://doi.org/10.1249/MSS.0b013e31802fa199

Armstrong LE, Epstein Y, Greenleaf JE, Haymes EM, Hubbard RW, Roberts WO, Thompson PD (1996) American College of Sports Medicine position stand: heat and cold illnesses during distance running. Med Sci Sports Exerc 28:i--x. PMID: 8970149

Breslow RG, Collins JE, Troyanos C, Cohen MC, D'Hemecourt P, Dyer KS, Baggish A (2021) Exertional heat stroke at the Boston Marathon: demographics and the environment. Med Sci Sports Exerc 53:1818--1825. https://doi.org/10.1249/MSS.0000000000002652

Brimicombe C, Lo CHB, Pappenberger F, Di Napoli C, Maciel P, Quintino T, Cornforth R, Cloke HL (2023) Wet bulb globe temperature: indicating extreme heat risk on a global grid. GeoHealth 7:e2022GH000701. https://doi.org/10.1029/2022GH000701

Br{\"o}de P, Fiala D, B{\l{}}a{\.{z}}ejczyk K, Holm{\'e}r I, Jendritzky G, Kampmann B, Tinz B, Havenith G (2012) Deriving the operational procedure for the Universal Thermal Climate Index (UTCI). Int J Biometeorol 56:481--494. https://doi.org/10.1007/s00484-011-0454-1

Budd GM (2008) Wet-bulb globe temperature (WBGT)---its history and its limitations. J Sci Med Sport 11:20--32. https://doi.org/10.1016/j.jsams.2007.07.003

Clark J, Konrad CE, Grundstein A (2024) The development and accuracy assessment of wet bulb globe temperature forecasts. Weather Forecast 39:403--419. https://doi.org/10.1175/WAF-D-23-0076.1

Cooper E, Grundstein A, Rosen A, Miles J, Ko J, Curry P (2017) An evaluation of portable wet bulb globe temperature monitor accuracy. J Athl Train 52:1161--1167. https://doi.org/10.4085/1062-6050-52.12.18

Ely MR, Cheuvront SN, Roberts WO, Montain SJ (2007) Impact of weather on marathon-running performance. Med Sci Sports Exerc 39:487--493. https://doi.org/10.1249/mss.0b013e31802d3aba

G{\'a}l CV, K{\'a}ntor N (2020) Modeling mean radiant temperature in outdoor spaces, a comparative numerical simulation and validation study. Urban Clim 32:100571. https://doi.org/10.1016/j.uclim.2019.100571

Grundstein A, Cooper E (2018) Assessment of the Australian Bureau of Meteorology wet bulb globe temperature model using weather station data. Int J Biometeorol 62:2205--2213. https://doi.org/10.1007/s00484-018-1624-1

Hersbach H, Bell B, Berrisford P, et al (2020) The ERA5 global reanalysis. Q J R Meteorol Soc 146:1999--2049. https://doi.org/10.1002/qj.3803

Honjo T, Seo Y, Yamasaki Y, Tsunematsu N, Yokoyama H, Yamato H, Mikami T (2018) Thermal comfort along the marathon course of the 2020 Tokyo Olympics. Int J Biometeorol 62:1407--1419. https://doi.org/10.1007/s00484-018-1539-x

ISO (2017) ISO 7243:2017 Ergonomics of the thermal environment --- Assessment of heat stress using the WBGT (wet bulb globe temperature) index. International Organization for Standardization, Geneva

Kamath HG, Sudharsan N, Singh M, Wallenberg N, Lindberg F, Niyogi D (2026a) SOLWEIG-GPU: GPU-accelerated thermal comfort modeling framework for urban digital twins. J Open Source Softw 11:9535. https://doi.org/10.21105/joss.09535

Kamath H, Zonato A, Sudharsan N (2026b) SOLWEIG-GPU, version 2.0.1 {[}software{]}. https://github.com/nvnsudharsan/SOLWEIG-GPU/releases/tag/v2.0.1; version 2.0 archived at Zenodo, https://doi.org/10.5281/zenodo.21081622

Kestrel Instruments (2026) Kestrel 5400 Heat Stress Tracker. https://kestrelmeters.com/kestrel-5400-heat-stress-tracker (accessed 22 Nov 2026)

Kong Q, Huber M (2022) Explicit calculations of wet-bulb globe temperature compared with approximations and why it matters for labor productivity. Earth's Future 10:e2021EF002334. https://doi.org/10.1029/2021EF002334

Kosaka E, Iida A, Vanos J, Middel A, Yokohari M, Brown R (2018) Microclimate variation and estimated heat stress of runners in the 2020 Tokyo Olympic Marathon. Atmosphere 9:192. https://doi.org/10.3390/atmos9050192

Lemke B, Kjellstrom T (2012) Calculating workplace WBGT from meteorological data: a tool for climate change assessment. Ind Health 50:267--278. https://doi.org/10.2486/indhealth.MS1352

Liljegren JC, Carhart RA, Lawday P, Tschopp S, Sharp R (2008) Modeling the wet bulb globe temperature using standard meteorological measurements. J Occup Environ Hyg 5:645--655. https://doi.org/10.1080/15459620802310770

Lindberg F, Grimmond CSB (2011) The influence of vegetation and building morphology on shadow patterns and mean radiant temperatures in urban areas: model development and evaluation. Theor Appl Climatol 105:311--323. https://doi.org/10.1007/s00704-010-0382-8

Lindberg F, Grimmond CSB, Gabey A, Huang B, Kent CW, Sun T, Theeuwes NE, J{\"a}rvi L, Ward HC, Capel-Timms I, Chang Y, Jonsson P, Krave N, Liu D, Meyer D, Olofson KFG, Tan J, W{\"a}stberg D, Xue L, Zhang Z (2018) Urban Multi-scale Environmental Predictor (UMEP): an integrated tool for city-based climate services. Environ Model Softw 99:70--87. https://doi.org/10.1016/j.envsoft.2017.09.020

Lindberg F, Holmer B, Thorsson S (2008) SOLWEIG 1.0 -- modelling spatial variations of 3D radiant fluxes and mean radiant temperature in complex urban settings. Int J Biometeorol 52:697--713. https://doi.org/10.1007/s00484-008-0162-7

Lindberg F, Onomura S, Grimmond CSB (2016) Influence of ground surface characteristics on the mean radiant temperature in urban areas. Int J Biometeorol 60:1439--1452. https://doi.org/10.1007/s00484-016-1135-x

Middel A, Krayenhoff ES (2019) Micrometeorological determinants of pedestrian thermal exposure during record-breaking heat in Tempe, Arizona: introducing the MaRTy observational platform. Sci Total Environ 687:137--151. https://doi.org/10.1016/j.scitotenv.2019.06.085

Pryor JL, Pryor RR, Grundstein A, Casa DJ (2017) The heat strain of various athletic surfaces: a comparison between observed and modeled wet-bulb globe temperatures. J Athl Train 52:1056--1064. https://doi.org/10.4085/1062-6050-52.11.15

Roberts WO (2006) Exertional heat stroke during a cool weather marathon: a case study. Med Sci Sports Exerc 38:1197--1203. https://doi.org/10.1249/01.mss.0000227302.80783.0f

Roberts WO (2010) Determining a ``do not start'' temperature for a marathon on the basis of adverse outcomes. Med Sci Sports Exerc 42:226--232. https://doi.org/10.1249/MSS.0b013e3181b1cdcf

Roberts WO, Armstrong LE, Sawka MN, Yeargin SW, Heled Y, O'Connor FG (2023) ACSM expert consensus statement on exertional heat illness: recognition, management, and return to activity. Curr Sports Med Rep 22:134--149. https://doi.org/10.1249/JSR.0000000000001058

Romps DM (2026) Wet-bulb temperature from pressure, relative humidity, and air temperature. J Appl Meteorol Climatol 65:285--298. https://doi.org/10.1175/JAMC-D-25-0130.1

Schroeder AN, Suriano ZJ, Kliethermes SA, Asplund CA, Roberts WO (2023) Using wet bulb globe temperature and physiological equivalent temperature as predicative models of medical stress in a marathon: analysis of 30 years of data from the Twin Cities Marathon. Clin J Sport Med 33:45--51. https://doi.org/10.1097/JSM.0000000000001079

Sengupta M, Habte A, Xie Y, Lopez A, Buster G (2018b) National Solar Radiation Database (NSRDB) {[}dataset{]}. DOE Open Energy Data Initiative (OEDI), National Renewable Energy Laboratory. https://doi.org/10.25984/1810289

Sengupta M, Xie Y, Lopez A, Habte A, Maclaurin G, Shelby J (2018a) The National Solar Radiation Data Base (NSRDB). Renew Sustain Energy Rev 89:51--60. https://doi.org/10.1016/j.rser.2018.03.003

Shonk JKP, Blunn LP, Kumar V, Wurtz J, Masson V (2026) UCanWBGT: urban street canyon heat stress calculation for weather and climate models. Q J R Meteorol Soc 152:e70082. https://doi.org/10.1002/qj.70082

Suriano ZJ, Durkee J, Quire M, Chiampas G (2026) Spatial variations in wet-bulb globe temperature during the Bank of America Chicago Marathon. Int J Biometeorol 70:292. https://doi.org/10.1007/s00484-026-03361-8

Thorsson S, Rayner D, Palm G, Lindberg F, Carlstr{\"o}m E, B{\"o}rjesson M, Nilson F, Khorram-Manesh A, Holmer B (2021) Is physiological equivalent temperature (PET) a superior screening tool for heat stress risk than wet-bulb globe temperature (WBGT) index? Eight years of data from the Gothenburg half marathon. Br J Sports Med 55:825--830. https://doi.org/10.1136/bjsports-2019-100632

U.S. Geological Survey (2019) USGS Lidar Point Cloud IL 4-County Cook 2017, 3D Elevation Program. Registry of Open Data on AWS, https://registry.opendata.aws/usgs-lidar/ (accessed 6 December 2026)

Vanos JK, Kosaka E, Iida A, Yokohari M, Middel A, Scott-Fleming I, Brown RD (2019) Planning for spectator thermal comfort and health in the face of extreme heat: the Tokyo 2020 Olympic marathons. Sci Total Environ 657:904--917. https://doi.org/10.1016/j.scitotenv.2018.11.447

Vihma T (2010) Effects of weather on the performance of marathon runners. Int J Biometeorol 54:297--306. https://doi.org/10.1007/s00484-009-0280-x

Warren RA (2025) A consistent treatment of mixed-phase saturation for atmospheric thermodynamics. Q J R Meteorol Soc 151:e4866. https://doi.org/10.1002/qj.4866

Yaglou CP, Minard D (1957) Control of heat casualties at military training centers. AMA Arch Ind Health 16:302--316. PMID: 13457450

Zippenfenig P (2024) Open-Meteo.com Weather API, version 1.4.0 {[}software{]}. Zenodo. https://doi.org/10.5281/zenodo.14582479

Zonato A, Kamath HG, Sudharsan N, Monaco L, Kittner J, Wolf L, Demuzere M, Middel A, Bechtel B, Milelli M (2026) GLIDE-SOL: a GPU-accelerated global lightweight infrastructure for diagnostic environmental modeling with SOLWEIG. Geosci Model Dev 19:7389--7413. https://doi.org/10.5194/gmd-19-7389-2026

\clearpage
\appendix
\section{Supplementary material}

\textbf{Table S1.} WBGT bias and RMSE by station and race day for SOLWEIG-GPU with ERA5-F and SEN-F forcing (uncorrected, surveyed tripod cell).

{\def\LTcaptype{none} 
\begin{longtable}[]{@{}
  >{\raggedright\arraybackslash}p{(\linewidth - 12\tabcolsep) * \real{0.1429}}
  >{\raggedright\arraybackslash}p{(\linewidth - 12\tabcolsep) * \real{0.1429}}
  >{\raggedright\arraybackslash}p{(\linewidth - 12\tabcolsep) * \real{0.1429}}
  >{\raggedright\arraybackslash}p{(\linewidth - 12\tabcolsep) * \real{0.1429}}
  >{\raggedright\arraybackslash}p{(\linewidth - 12\tabcolsep) * \real{0.1429}}
  >{\raggedright\arraybackslash}p{(\linewidth - 12\tabcolsep) * \real{0.1429}}
  >{\raggedright\arraybackslash}p{(\linewidth - 12\tabcolsep) * \real{0.1429}}@{}}
\toprule\noalign{}
\begin{minipage}[b]{\linewidth}\raggedright
Station
\end{minipage} & \begin{minipage}[b]{\linewidth}\raggedright
Race day
\end{minipage} & \begin{minipage}[b]{\linewidth}\raggedright
Hours
\end{minipage} & \begin{minipage}[b]{\linewidth}\raggedright
Bias, ERA5-F (\textdegree{}C)
\end{minipage} & \begin{minipage}[b]{\linewidth}\raggedright
Bias, SEN-F (\textdegree{}C)
\end{minipage} & \begin{minipage}[b]{\linewidth}\raggedright
RMSE, ERA5-F (\textdegree{}C)
\end{minipage} & \begin{minipage}[b]{\linewidth}\raggedright
RMSE, SEN-F (\textdegree{}C)
\end{minipage} \\
\midrule\noalign{}
\endhead
\bottomrule\noalign{}
\endlastfoot
AS11 & 2022-10-09 & 8 & -4.6 & -0.3 & 5.2 & 0.7 \\
AS11 & 2023-10-08 & 6 & -1.2 & -0.6 & 1.3 & 0.7 \\
AS11 & 2024-10-13 & 6 & -1.5 & -1.0 & 1.7 & 1.1 \\
AS11 & 2025-10-12 & 6 & -5.0 & -2.5 & 5.3 & 2.8 \\
AS11 & 2026-10-11 & 6 & -6.0 & -1.6 & 6.1 & 1.7 \\
AS15 & 2022-10-09 & 8 & -5.4 & -1.6 & 6.0 & 1.9 \\
AS15 & 2023-10-08 & 7 & -2.2 & -1.2 & 2.3 & 1.3 \\
AS15 & 2024-10-13 & 7 & -2.9 & -1.5 & 3.2 & 1.8 \\
AS15 & 2025-10-12 & 7 & -4.4 & -2.2 & 4.7 & 2.4 \\
AS15 & 2026-10-11 & 7 & -5.8 & -2.0 & 5.9 & 2.3 \\
AS18 & 2022-10-09 & 9 & -5.7 & -1.2 & 6.0 & 1.5 \\
AS18 & 2023-10-08 & 8 & -2.1 & -1.1 & 2.3 & 1.3 \\
AS18 & 2024-10-13 & 8 & -3.1 & -1.6 & 3.4 & 2.0 \\
AS18 & 2025-10-12 & 9 & -5.6 & -2.4 & 5.9 & 2.6 \\
AS18 & 2026-10-11 & 8 & -5.5 & -2.2 & 5.6 & 2.3 \\
AS5 & 2022-10-09 & 5 & -4.9 & -1.5 & 5.5 & 1.5 \\
AS5 & 2023-10-08 & 4 & -2.3 & -1.2 & 2.5 & 1.2 \\
AS5 & 2024-10-13 & 4 & -3.4 & -2.6 & 3.7 & 2.8 \\
AS5 & 2025-10-12 & 5 & -4.5 & -1.3 & 4.6 & 2.3 \\
AS5 & 2026-10-11 & 4 & -5.7 & -1.5 & 5.8 & 1.6 \\
FC & 2022-10-09 & 10 & -4.2 & -1.2 & 4.7 & 2.0 \\
FC & 2023-10-08 & 10 & -0.7 & -0.4 & 1.9 & 1.6 \\
FC & 2024-10-13 & 9 & -2.3 & -1.3 & 2.7 & 1.6 \\
FC & 2025-10-12 & 9 & -4.7 & -2.6 & 4.8 & 2.7 \\
FC & 2026-10-11 & 8 & -4.5 & -2.0 & 4.7 & 2.0 \\
\end{longtable}
}

\textbf{Table S2.} SOLWEIG-GPU configurations and point-model baselines including LIL-MDW (Liljegren model with Midway Airport METAR), on the 142 station-hours where all inputs exist (Midway lacks the 2025 race morning; airport times are UTC and were shifted to local time).

{\def\LTcaptype{none} 
\begin{longtable}[]{@{}
  >{\raggedright\arraybackslash}p{(\linewidth - 8\tabcolsep) * \real{0.2000}}
  >{\raggedright\arraybackslash}p{(\linewidth - 8\tabcolsep) * \real{0.2000}}
  >{\raggedright\arraybackslash}p{(\linewidth - 8\tabcolsep) * \real{0.2000}}
  >{\raggedright\arraybackslash}p{(\linewidth - 8\tabcolsep) * \real{0.2000}}
  >{\raggedright\arraybackslash}p{(\linewidth - 8\tabcolsep) * \real{0.2000}}@{}}
\toprule\noalign{}
\begin{minipage}[b]{\linewidth}\raggedright
Model (142 station-hours with Midway data; no 2025)
\end{minipage} & \begin{minipage}[b]{\linewidth}\raggedright
Bias (\textdegree{}C)
\end{minipage} & \begin{minipage}[b]{\linewidth}\raggedright
MAE (\textdegree{}C)
\end{minipage} & \begin{minipage}[b]{\linewidth}\raggedright
RMSE (\textdegree{}C)
\end{minipage} & \begin{minipage}[b]{\linewidth}\raggedright
r
\end{minipage} \\
\midrule\noalign{}
\endhead
\bottomrule\noalign{}
\endlastfoot
SOLWEIG-GPU (ERA5-F) & -3.67 & 3.73 & 4.34 & 0.90 \\
SOLWEIG-GPU (SEN-F) & -1.33 & 1.48 & 1.73 & 0.98 \\
SOLWEIG-GPU (SEN-F) + TA & -0.98 & 1.30 & 1.62 & 0.97 \\
SOLWEIG-GPU (SEN-F, corrected) & -0.16 & 1.04 & 1.42 & 0.96 \\
LIL-SEN & +1.24 & 1.67 & 2.05 & 0.96 \\
LIL-MDW & -0.31 & 1.47 & 2.20 & 0.92 \\
LIL-ERA5 & -0.73 & 1.71 & 2.46 & 0.90 \\
\end{longtable}
}

\textbf{Table S3.} Block-bootstrap 95\% intervals by race day and by station.

{\def\LTcaptype{none} 
\begin{longtable}[]{@{}
  >{\raggedright\arraybackslash}p{(\linewidth - 8\tabcolsep) * \real{0.2000}}
  >{\raggedright\arraybackslash}p{(\linewidth - 8\tabcolsep) * \real{0.2000}}
  >{\raggedright\arraybackslash}p{(\linewidth - 8\tabcolsep) * \real{0.2000}}
  >{\raggedright\arraybackslash}p{(\linewidth - 8\tabcolsep) * \real{0.2000}}
  >{\raggedright\arraybackslash}p{(\linewidth - 8\tabcolsep) * \real{0.2000}}@{}}
\toprule\noalign{}
\begin{minipage}[b]{\linewidth}\raggedright
Scope
\end{minipage} & \begin{minipage}[b]{\linewidth}\raggedright
Model
\end{minipage} & \begin{minipage}[b]{\linewidth}\raggedright
Hours
\end{minipage} & \begin{minipage}[b]{\linewidth}\raggedright
Bias (\textdegree{}C) {[}95\% interval{]}
\end{minipage} & \begin{minipage}[b]{\linewidth}\raggedright
RMSE (\textdegree{}C) {[}95\% interval{]}
\end{minipage} \\
\midrule\noalign{}
\endhead
\bottomrule\noalign{}
\endlastfoot
2022-10-09 & SOLWEIG-GPU (ERA5-F) & 40 & -4.96 {[}-5.49, -4.46{]} & 5.46 {[}4.98, 5.91{]} \\
2022-10-09 & SOLWEIG-GPU (SEN-F) & 40 & -1.14 {[}-1.48, -0.69{]} & 1.63 {[}1.21, 1.91{]} \\
2022-10-09 & SOLWEIG-GPU (SEN-F, corrected) & 40 & +0.71 {[}+0.42, +1.05{]} & 1.86 {[}1.60, 2.24{]} \\
2022-10-09 & LIL-SEN & 40 & +2.25 {[}+1.77, +2.49{]} & 2.89 {[}2.50, 3.08{]} \\
2022-10-09 & LIL-ERA5 & 40 & -2.02 {[}-2.39, -1.62{]} & 3.67 {[}3.42, 4.00{]} \\
2023-10-08 & SOLWEIG-GPU (ERA5-F) & 35 & -1.59 {[}-2.19, -1.01{]} & 2.07 {[}1.73, 2.37{]} \\
2023-10-08 & SOLWEIG-GPU (SEN-F) & 35 & -0.83 {[}-1.16, -0.52{]} & 1.33 {[}1.03, 1.54{]} \\
2023-10-08 & SOLWEIG-GPU (SEN-F, corrected) & 35 & -0.14 {[}-0.41, +0.10{]} & 1.02 {[}0.51, 1.41{]} \\
2023-10-08 & LIL-SEN & 35 & +0.86 {[}+0.60, +1.07{]} & 1.47 {[}1.07, 1.76{]} \\
2023-10-08 & LIL-ERA5 & 35 & +1.20 {[}+0.69, +1.63{]} & 1.94 {[}1.41, 2.38{]} \\
2024-10-13 & SOLWEIG-GPU (ERA5-F) & 34 & -2.60 {[}-3.10, -2.01{]} & 2.98 {[}2.35, 3.45{]} \\
2024-10-13 & SOLWEIG-GPU (SEN-F) & 34 & -1.51 {[}-1.92, -1.23{]} & 1.85 {[}1.48, 2.29{]} \\
2024-10-13 & SOLWEIG-GPU (SEN-F, corrected) & 34 & -1.27 {[}-1.69, -0.96{]} & 1.69 {[}1.23, 2.18{]} \\
2024-10-13 & LIL-SEN & 34 & -0.21 {[}-0.92, +0.20{]} & 1.30 {[}0.88, 1.75{]} \\
2024-10-13 & LIL-ERA5 & 34 & -0.89 {[}-1.59, -0.29{]} & 1.84 {[}1.35, 2.30{]} \\
2025-10-12 & SOLWEIG-GPU (ERA5-F) & 36 & -4.87 {[}-5.29, -4.50{]} & 5.11 {[}4.69, 5.56{]} \\
2025-10-12 & SOLWEIG-GPU (SEN-F) & 36 & -2.29 {[}-2.53, -1.88{]} & 2.59 {[}2.43, 2.72{]} \\
2025-10-12 & SOLWEIG-GPU (SEN-F, corrected) & 36 & -0.75 {[}-0.96, -0.30{]} & 1.59 {[}1.34, 1.92{]} \\
2025-10-12 & LIL-SEN & 36 & +0.63 {[}+0.48, +0.80{]} & 1.48 {[}0.83, 2.22{]} \\
2025-10-12 & LIL-ERA5 & 36 & -1.21 {[}-1.64, -0.74{]} & 1.63 {[}1.19, 2.06{]} \\
2026-10-11 & SOLWEIG-GPU (ERA5-F) & 33 & -5.42 {[}-5.86, -4.91{]} & 5.58 {[}5.09, 5.99{]} \\
2026-10-11 & SOLWEIG-GPU (SEN-F) & 33 & -1.91 {[}-2.08, -1.67{]} & 2.06 {[}1.80, 2.24{]} \\
2026-10-11 & SOLWEIG-GPU (SEN-F, corrected) & 33 & -0.10 {[}-0.31, +0.19{]} & 0.67 {[}0.56, 0.79{]} \\
2026-10-11 & LIL-SEN & 33 & +1.89 {[}+1.65, +2.14{]} & 1.99 {[}1.77, 2.20{]} \\
2026-10-11 & LIL-ERA5 & 33 & -1.06 {[}-1.58, -0.54{]} & 1.46 {[}1.19, 1.77{]} \\
AS11 & SOLWEIG-GPU (ERA5-F) & 32 & -3.73 {[}-5.29, -2.08{]} & 4.44 {[}2.75, 5.58{]} \\
AS11 & SOLWEIG-GPU (SEN-F) & 32 & -1.17 {[}-1.94, -0.55{]} & 1.58 {[}0.83, 2.25{]} \\
AS11 & SOLWEIG-GPU (SEN-F, corrected) & 32 & +0.00 {[}-0.73, +0.75{]} & 1.53 {[}0.72, 2.19{]} \\
AS11 & LIL-SEN & 32 & +1.39 {[}+0.62, +2.07{]} & 1.96 {[}0.93, 2.69{]} \\
AS11 & LIL-ERA5 & 32 & -0.70 {[}-1.78, +0.72{]} & 2.49 {[}1.42, 3.51{]} \\
AS15 & SOLWEIG-GPU (ERA5-F) & 36 & -4.16 {[}-5.37, -2.89{]} & 4.71 {[}3.29, 5.74{]} \\
AS15 & SOLWEIG-GPU (SEN-F) & 36 & -1.71 {[}-2.05, -1.41{]} & 1.99 {[}1.61, 2.30{]} \\
AS15 & SOLWEIG-GPU (SEN-F, corrected) & 36 & -0.33 {[}-0.80, +0.14{]} & 1.25 {[}0.84, 1.54{]} \\
AS15 & LIL-SEN & 36 & +1.28 {[}+0.47, +2.07{]} & 1.90 {[}1.08, 2.54{]} \\
AS15 & LIL-ERA5 & 36 & -0.71 {[}-1.57, +0.31{]} & 2.13 {[}1.20, 3.10{]} \\
AS18 & SOLWEIG-GPU (ERA5-F) & 42 & -4.44 {[}-5.59, -3.06{]} & 4.91 {[}3.59, 5.85{]} \\
AS18 & SOLWEIG-GPU (SEN-F) & 42 & -1.70 {[}-2.16, -1.24{]} & 1.99 {[}1.54, 2.38{]} \\
AS18 & SOLWEIG-GPU (SEN-F, corrected) & 42 & -0.43 {[}-1.03, +0.28{]} & 1.42 {[}0.93, 1.77{]} \\
AS18 & LIL-SEN & 42 & +1.00 {[}+0.21, +1.83{]} & 1.95 {[}1.31, 2.62{]} \\
AS18 & LIL-ERA5 & 42 & -1.29 {[}-2.08, -0.19{]} & 2.36 {[}1.70, 2.97{]} \\
AS5 & SOLWEIG-GPU (ERA5-F) & 22 & -4.21 {[}-5.09, -3.13{]} & 4.63 {[}3.54, 5.43{]} \\
AS5 & SOLWEIG-GPU (SEN-F) & 22 & -1.59 {[}-2.07, -1.29{]} & 1.98 {[}1.46, 2.46{]} \\
AS5 & SOLWEIG-GPU (SEN-F, corrected) & 22 & -0.23 {[}-1.36, +0.51{]} & 1.80 {[}0.96, 2.41{]} \\
AS5 & LIL-SEN & 22 & +0.49 {[}-0.76, +1.35{]} & 2.07 {[}1.47, 2.56{]} \\
AS5 & LIL-ERA5 & 22 & -1.51 {[}-2.31, -0.59{]} & 2.51 {[}1.40, 3.45{]} \\
FC & SOLWEIG-GPU (ERA5-F) & 46 & -3.23 {[}-4.49, -1.73{]} & 3.90 {[}2.79, 4.72{]} \\
FC & SOLWEIG-GPU (SEN-F) & 46 & -1.43 {[}-2.09, -0.80{]} & 2.03 {[}1.68, 2.42{]} \\
FC & SOLWEIG-GPU (SEN-F, corrected) & 46 & -0.33 {[}-0.86, +0.19{]} & 1.41 {[}1.07, 1.65{]} \\
FC & LIL-SEN & 46 & +1.20 {[}+0.49, +1.90{]} & 1.92 {[}1.15, 2.51{]} \\
FC & LIL-ERA5 & 46 & -0.26 {[}-1.10, +0.82{]} & 2.18 {[}1.25, 2.86{]} \\
\end{longtable}
}

\textbf{Table S4.} ACSM risk category assigned by each method, by observed category (counts of station-hours; no hour reached very high).

{\def\LTcaptype{none} 
\begin{longtable}[]{@{}
  >{\raggedright\arraybackslash}p{(\linewidth - 10\tabcolsep) * \real{0.1667}}
  >{\raggedright\arraybackslash}p{(\linewidth - 10\tabcolsep) * \real{0.1667}}
  >{\raggedright\arraybackslash}p{(\linewidth - 10\tabcolsep) * \real{0.1667}}
  >{\raggedright\arraybackslash}p{(\linewidth - 10\tabcolsep) * \real{0.1667}}
  >{\raggedright\arraybackslash}p{(\linewidth - 10\tabcolsep) * \real{0.1667}}
  >{\raggedright\arraybackslash}p{(\linewidth - 10\tabcolsep) * \real{0.1667}}@{}}
\toprule\noalign{}
\begin{minipage}[b]{\linewidth}\raggedright
Observed category
\end{minipage} & \begin{minipage}[b]{\linewidth}\raggedright
Hours
\end{minipage} & \begin{minipage}[b]{\linewidth}\raggedright
SOLWEIG-GPU (ERA5-F): low / moderate / high
\end{minipage} & \begin{minipage}[b]{\linewidth}\raggedright
SOLWEIG-GPU (SEN-F): low / moderate / high
\end{minipage} & \begin{minipage}[b]{\linewidth}\raggedright
SOLWEIG-GPU (SEN-F, corrected): low / moderate / high
\end{minipage} & \begin{minipage}[b]{\linewidth}\raggedright
LIL-SEN: low / moderate / high
\end{minipage} \\
\midrule\noalign{}
\endhead
\bottomrule\noalign{}
\endlastfoot
Low & 114 & 114 / 0 / 0 & 114 / 0 / 0 & 107 / 7 / 0 & 103 / 11 / 0 \\
Moderate & 49 & 49 / 0 / 0 & 32 / 17 / 0 & 14 / 34 / 1 & 3 / 36 / 10 \\
High & 15 & 6 / 9 / 0 & 0 / 13 / 2 & 0 / 2 / 13 & 0 / 0 / 15 \\
\end{longtable}
}

\textbf{Table S5.} Sensitivity of high-risk detection to the threshold (applied to observed and modelled WBGT alike), 178 station-hours; all high-risk hours fall on race day 2026.

{\def\LTcaptype{none} 
\begin{longtable}[]{@{}
  >{\raggedright\arraybackslash}p{(\linewidth - 12\tabcolsep) * \real{0.1429}}
  >{\raggedright\arraybackslash}p{(\linewidth - 12\tabcolsep) * \real{0.1429}}
  >{\raggedright\arraybackslash}p{(\linewidth - 12\tabcolsep) * \real{0.1429}}
  >{\raggedright\arraybackslash}p{(\linewidth - 12\tabcolsep) * \real{0.1429}}
  >{\raggedright\arraybackslash}p{(\linewidth - 12\tabcolsep) * \real{0.1429}}
  >{\raggedright\arraybackslash}p{(\linewidth - 12\tabcolsep) * \real{0.1429}}
  >{\raggedright\arraybackslash}p{(\linewidth - 12\tabcolsep) * \real{0.1429}}@{}}
\toprule\noalign{}
\begin{minipage}[b]{\linewidth}\raggedright
High-risk threshold (\textdegree{}C)
\end{minipage} & \begin{minipage}[b]{\linewidth}\raggedright
Observed high-risk hours
\end{minipage} & \begin{minipage}[b]{\linewidth}\raggedright
ERA5-F: hits / false alarms
\end{minipage} & \begin{minipage}[b]{\linewidth}\raggedright
SEN-F: hits / false alarms
\end{minipage} & \begin{minipage}[b]{\linewidth}\raggedright
SEN-F, corrected: hits / false alarms
\end{minipage} & \begin{minipage}[b]{\linewidth}\raggedright
LIL-SEN: hits / false alarms
\end{minipage} & \begin{minipage}[b]{\linewidth}\raggedright
LIL-ERA5: hits / false alarms
\end{minipage} \\
\midrule\noalign{}
\endhead
\bottomrule\noalign{}
\endlastfoot
22.5 & 16 & 0 / 0 & 2 / 0 & 16 / 2 & 16 / 12 & 13 / 0 \\
23.0 & 15 & 0 / 0 & 2 / 0 & 13 / 1 & 15 / 10 & 12 / 1 \\
23.5 & 9 & 0 / 0 & 1 / 0 & 8 / 3 & 9 / 13 & 6 / 3 \\
24.0 & 8 & 0 / 0 & 0 / 0 & 5 / 2 & 8 / 12 & 6 / 3 \\
\end{longtable}
}

\begin{figure}[htbp]\centering
\includegraphics[width=\linewidth]{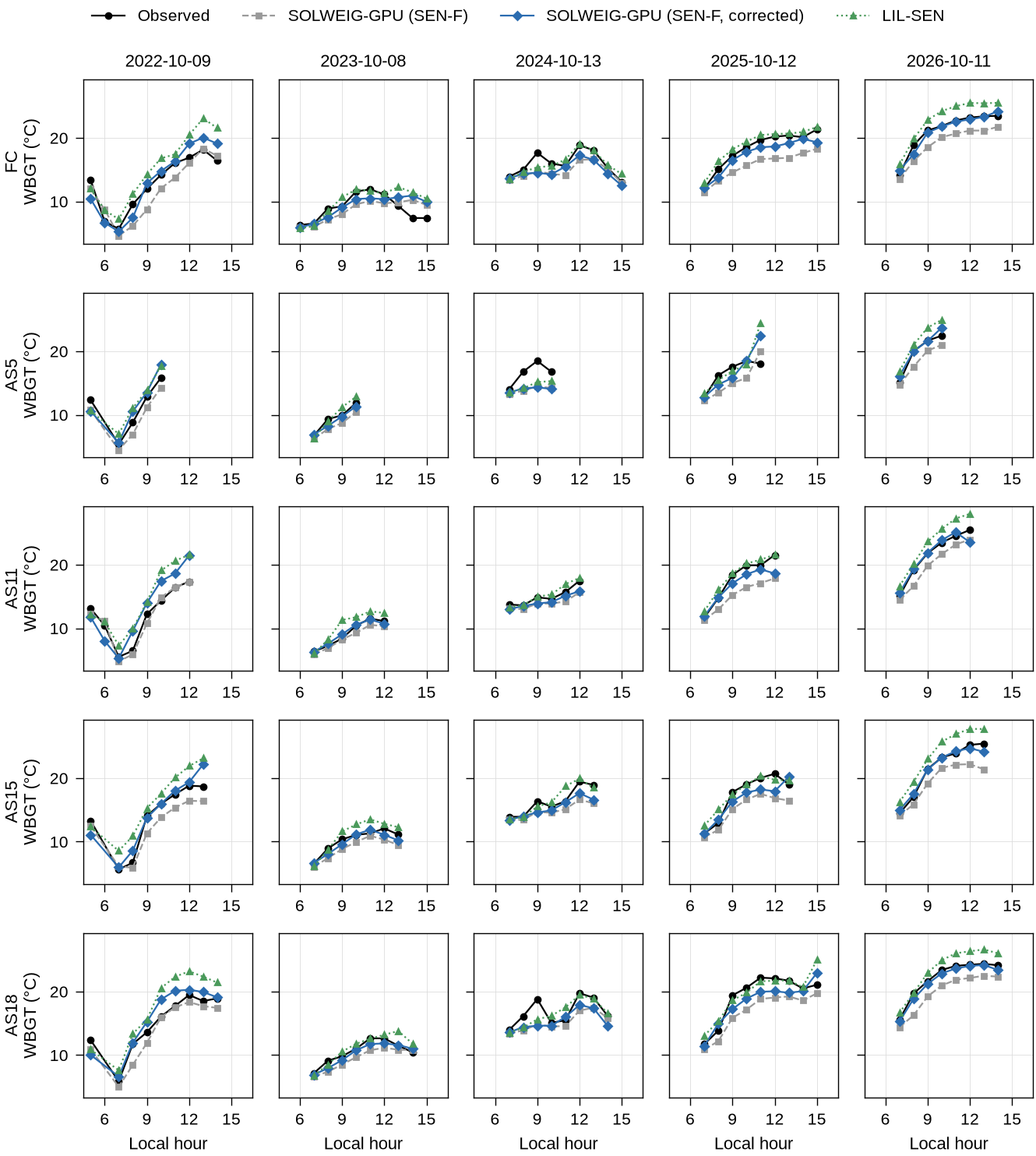}
\caption*{\textbf{Figure S1.} Hourly observed and modelled WBGT at every station and race day: observations (black), SOLWEIG-GPU (SEN-F) (grey), SOLWEIG-GPU (SEN-F, corrected) (blue) and LIL-SEN (green). Model values at the surveyed tripod positions.}
\end{figure}

\end{document}